\documentclass[letterpaper, 10 pt, conference]{ieeeconf}
\IEEEoverridecommandlockouts
\usepackage{multirow}
\usepackage{subfig}
\usepackage{graphicx}
\providecommand{\figurename}{Fig.} 
\usepackage{hyperref}
\usepackage{amsmath,amssymb,amsfonts}

\def\BibTeX{{\rm B\kern-.05em{\sc i\kern-.025em b}\kern-.08em
    T\kern-.1667em\lower.7ex\hbox{E}\kern-.125emX}}

\title{\LARGE \bf
Autonomous Driving as Physical AI Coach \\for High-Performance Driving
}

\author{Makoto Suminaka\textsuperscript{\textsection}, Hiroshi Yasuda\textsuperscript{\textsection}, Jonathan Y. Goh, Michael Thompson, John Subosits
\thanks{
$^{*}$ Toyota Research Institute, Los Altos, CA, USA. Contact emails:
{\{makoto.suminaka, hiroshi.yasuda, jon.goh, michael.thompson, john.subosits\}@tri.global}. }
}

\begin{document}

\maketitle
\begingroup
\footnotesize
\noindent
\copyright~2026 IEEE. Personal use of this material is permitted.
Permission from IEEE must be obtained for all other uses,
in any current or future media, including
reprinting/republishing this material for advertising or
promotional purposes, creating new collective works, for
resale or redistribution to servers or lists, or reuse of
any copyrighted component of this work in other works.

\par\smallskip
\noindent
Published in the 2026 IEEE International Conference on
Systems, Man, and Cybernetics (SMC).
DOI: \href{https://doi.org/10.1109/SMC63593.2026.11788824}%
{10.1109/SMC63593.2026.11788824}
\par
\endgroup

\begingroup
\renewcommand\thefootnote{\textsection}
\footnotetext{Equal contribution}
\endgroup

\begin{abstract}
Acquiring high-performance driving skills at the limits of vehicle dynamics is difficult, as it requires precise coordination of control inputs and bodily perception of acceleration and load transfer, which is unavailable outside the actual environment. This study investigates whether autonomous driving (AD) systems can serve as embodied teaching agents by providing physically experienced demonstrations. We compare AD ride-along with video-based observation in a between-subject study (N = 8). Despite the small sample size, results from this pilot study show consistent trends that motivate a larger confirmation study: AD ride-along led to greater performance improvement, better short-term retention, and stronger transfer to a reversed track, along with increased utilization of speed and lateral acceleration.
These findings suggest that embodied exposure enabled recalibration of perceived control limits, supporting the development of generalizable skills rather than memorization of the trajectory and control. This highlights the potential of AD systems as an expert demonstration for driving skill acquisition. 
These results are exploratory and should be interpreted as hypothesis-generating rather than confirmatory.
\end{abstract}


\section{Introduction} \label{introduction}

Acquiring advanced motor skills at the limits of vehicle dynamics remains difficult for human drivers. High-speed driving near tire friction limits involves non-linear vehicle behavior and requires precise coordination of throttle, braking, and steering. 
Developing such perception-action policies further depends on somatosensory and vestibular feedback from acceleration and load transfer, which is unavailable outside the actual environment.
Therefore, high-performance driving education (HPDE) commonly uses instructor demonstration with a student ride-along~\cite{Bentley2023-az} to expose novices to these physical cues and help them develop appropriate perceptual sensitivity. By experiencing expert maneuvers from the passenger seat, learners can directly perceive vehicle dynamics through bodily sensation. While observing recorded videos of expert driving is a more accessible training method, it only provides visual and auditory feedback, which constrains the learner’s ability to internalize the physical aspects of high-performance vehicle control.
Recent advances in autonomous driving (AD) systems capable of operating near tire friction limits~\cite{Thompson2024AdaptiveNMPC, Wischnewski2021TMPC, Muraleedharan2025RMPC} introduce a new opportunity: using AD as a ride-along training platform. Such systems can function as expert drivers, delivering consistent, repeatable demonstrations of high-performance driving.

This study investigates whether AD ride-along can support human learning of high-performance vehicle control. We compare two observational learning conditions: (1) embodied observation through AD ride-along (Target), and (2) video-based observation of the same driving behavior (Control). The goal is to examine how physically experienced demonstrations influence skill acquisition, retention, and transfer.

The contributions of this work are as follows. 
\begin{itemize}
    \item We present one of the first empirical studies using a real autonomous vehicle as a teaching agent performing near-friction-limit driving.
    \item We provide evidence on how embodied exposure to expert-level vehicle dynamics influences human performance, control behavior, and transfer.
    \item Despite a small sample (N = 8), we report consistent trends across multiple independent measures. We explicitly frame this as a pilot study; the convergent evidence is intended to motivate and inform a follow-up study rather than support statistical inference.
\end{itemize}
\section{Related Work} \label{related_work}
Observational learning in motor skill acquisition is not only widely used in practice but has also been thoroughly studied from a theoretical perspective~\cite{Schmidt2013-qz, Ste-Marie2012-bx, Bandura1986-wd}.

In the driving domain, research in young driver training provides evidence that watching videos of hazardous scenarios with expert gaze overlay can measurably improve subsequent manual driving performance~\cite{Pradhan2009-sh, Yamani2018-ks, Glassman2024-dx}. However, the demonstrated benefits of observation apply to the tactical and strategic levels of Michon's hierarchical driving model~\cite{Michon1985-qs}, not the operational level of continuous vehicle control.
At the operational level, research in the advanced driver assistance systems (ADAS) domain has linked partial automation to skill degradation~\cite{De_Winter2022-qy, Miller2019-av}. Miller and Boyle~\cite{Miller2019-av}, for instance, found that passive exposure to a lane-keeping system degraded manual lateral control following withdrawal of the automation.
However, this occurs outside of the education and training context, where the driver is likely neither motivated to learn nor paying attention to the vehicle control.

While traditional observational learning focuses on visual observation, high-performance driving at friction limits requires somatosensory and vestibular feedback.
Ziv~\cite{Ziv2023-gu} frames this through embodied cognition and ecological psychology, arguing that racing skill acquisition requires embodied learning to perceive affordances. This directly predicts that learning approaches preserving the multi-sensory structure of vehicle dynamics will outperform visual-only observation.
Yasuda and Chen~\cite{Yasuda2023-av}, through a video-observation-based study, found that drivers' mental models of automated counter steering are systematically incorrect even among experienced motorsport drivers, underscoring that vehicle dynamics at the limits are hard to infer without direct physical exposure.

Recent works have explored AI systems as pedagogical agents for high-performance driving skills.
Kaufman et al.~\cite{Kaufman2024-lf} showed that an AI coach with autonomous driving capability, combined with explanatory visual and auditory feedback, effectively improved novice performance driving skills.
Costa et al.~\cite{Costa2025-rm} demonstrated that conversational AI coaching after driving sessions supported skill development.
These studies were conducted in driving simulators and focused primarily on semantic feedback to drivers.
Some other works focus on assistance using vehicle control on a real vehicle platform.
Dallas et al.~\cite{Dallas2025-nl} used a shared control system to decompose drift training into separate steering and throttle subtasks, demonstrating that the decomposition facilitated skill acquisition.
Yasuda et al.~\cite{Yasuda2024-xv} demonstrated that emulating low-friction surface conditions enabled drift training at reduced speeds, making it safer and more accessible to novices.
Both studies provided an easier yet ecologically valid training environment through advanced vehicle control technology.

None of these prior works has examined the effect of an AD ride-along experience using a real autonomous vehicle operating near the friction limit. Our study directly addresses this gap.
\section{Autonomous Driving System} \label{Autonomous Driving System}

\subsubsection{Experimental Vehicle} \label{Experiment Vehicle}
\begin{figure}[htbp]
    \centering
    \includegraphics[width=0.8\linewidth]{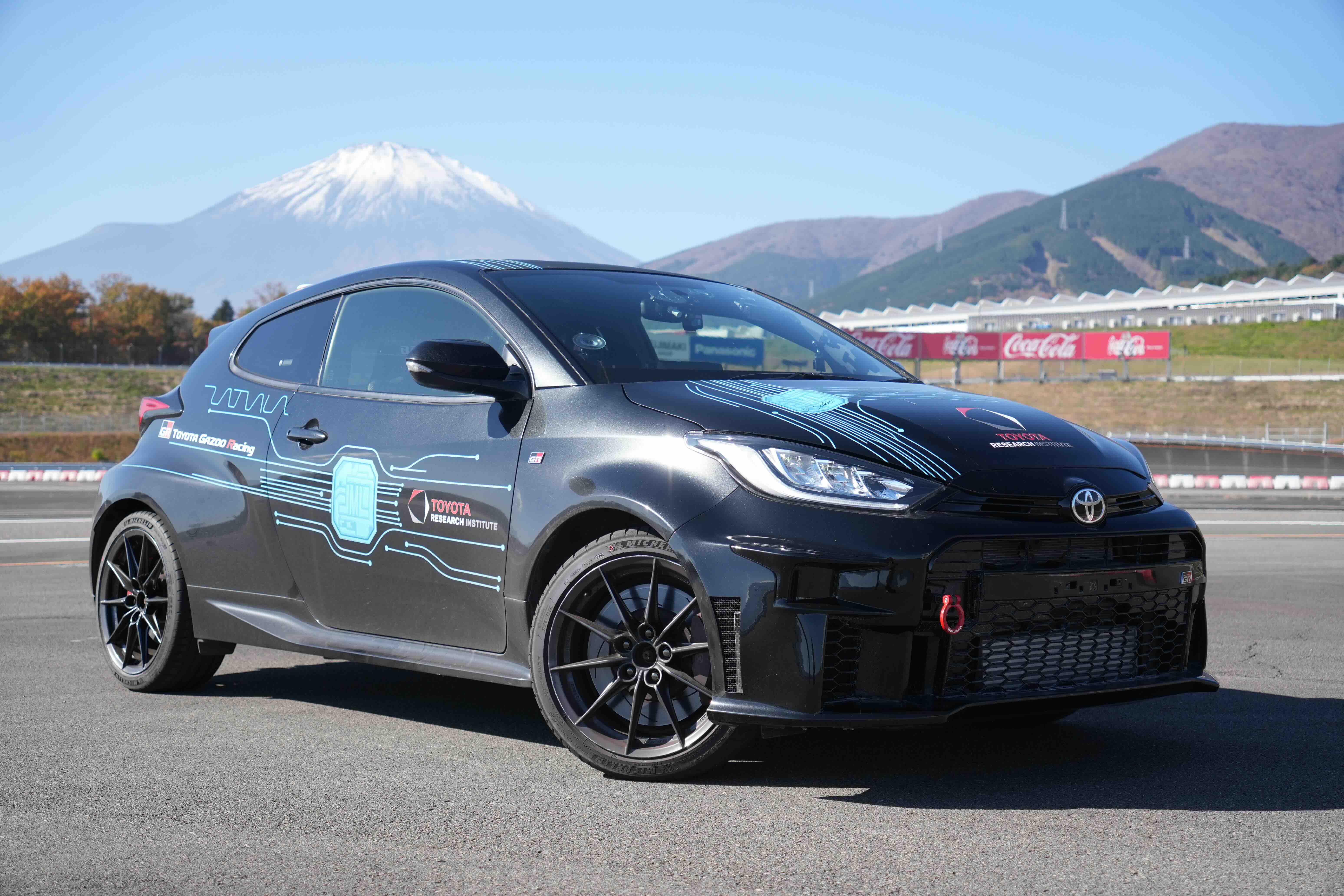}
    \caption{The experimental vehicle: Toyota GR Yaris with AD capability.}
    \label{fig:Kanata}
\end{figure}

Our study was conducted with a Toyota GR Yaris modified for autonomous racing (see \figurename~\ref{fig:Kanata}). Vehicle state estimation was obtained at 200 Hz using an OxTS RT3003 RTK-GPS/IMU system. The model predictive controller (MPC) was executed on a RAVE ATC8110-F ruggedized computer with an Intel Xeon E-2278GE processor. Control commands were transmitted to a dSPACE MicroAutoBox II, which handled the vehicle's low-level real-time actuation.

\subsubsection{Control Algorithm}\label{Control Algorithm}
The AD controller follows the nonlinear MPC framework developed in our prior work~\cite{Thompson2024AdaptiveNMPC}. 
A single-track model with Fiala Brush tire dynamics is used to capture tire saturation near friction limits. 
A time-optimal trajectory was computed offline prior to the study. This established a 26.8 s performance benchmark, which was later used to calculate the performance metric. 
The vehicle performs online nonlinear MPC to minimize time while referencing the precomputed offline trajectory.

\subsubsection{Track Layout}\label{Track Layout}
\begin{figure}[htbp]
    \centering
    \includegraphics[width=0.8\linewidth]{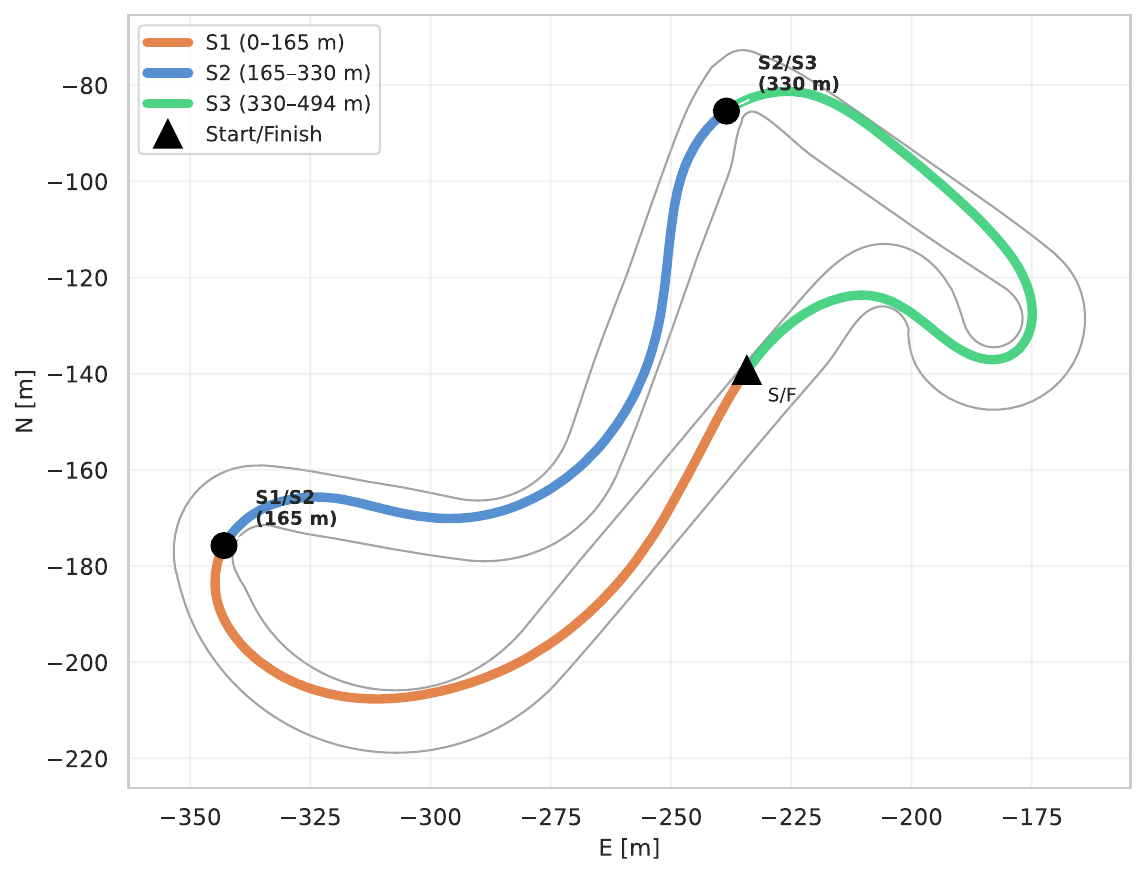}
    \caption{Track layout including three distinct segments}
    \label{fig:course_map}
\end{figure}

The study was conducted on a closed-course circuit track in the skidpad at Fuji Speedway in Japan. The layout is illustrated in \figurename~\ref{fig:course_map}, and was designed to induce limit-handling behavior across multiple driving regimes. The configuration intentionally combines three segments within a compact track layout that highlight \textbf{S1}) long straights and a decreasing radius corner, \textbf{S2}) higher-speed sweeping corners, and \textbf{S3}) low-speed tight corners. \textbf{S1} allows sustained acceleration and corner-adapted deceleration, requiring precise throttle and brake modulation. \textbf{S2} emphasizes lateral stability and smooth steering control near tire force saturation. \textbf{S3} demands aggressive braking, rapid load transfer management, and accurate trajectory shaping. Each corner also sets up the next segment, requiring attention to exit conditions. This heterogeneous structure ensures that participants are exposed to both longitudinal-dominant and lateral-dominant tire utilization.

To evaluate skill transfer beyond simple trajectory memorization, participants were also asked to drive in the reverse direction of the same layout. While the geometric constraints remain identical, the sequence and directional flow of corners change substantially. This allows differentiation between genuine motor skill internalization and environment-specific memorization.

\section{Method} \label{Method}
\subsection{Participants} \label{Participants}
Participants were eight males in the vehicle industry, with intermediate driving skills. Although all had prior exposure to limit-handling driving as part of vehicle operation training, none regularly engaged in high-limit driving. Also, None of the participants were professional racing drivers or regularly engaged in motorsports. Some had limited recreational experience (e.g., occasional track-day participation)..

\subsection{Experiment Design} \label{Experiment Design}
The study was between subject study with two conditions ($N=4$ per group).
\begin{itemize}
    \item \textbf{Target Group}: Embodied observational learning via AD ride-along: Experience the AD laps in the driver's seat.
    \item \textbf{Control Group}: Observational learning via video-based self-study: Watch a video footage of the AD maneuvers for the same duration as the Target Group's training.
\end{itemize}

\subsection{Procedure} \label{Procedure}
The experiment followed the procedure below:
\begin{enumerate}
    \item \textbf{Familiarization}: Participants performed a 10-minute warm-up to familiarize themselves with the vehicle.
    \item \textbf{Initial Assessment}: Participants performed 5 laps to assess initial driving skill, followed by 5 laps on a reverse track.
    \item \textbf{Observational Learning Phase}:
    \begin{itemize}
        \item The \textbf{Target Group} experienced 10 minutes of AD ride-along (5 laps, break, and 5 laps)
        \item The \textbf{Control Group} observed video recordings of the AD.
    \end{itemize}
    \item \textbf{Immediate Evaluation}: Participants drove 5 laps to measure immediate skill improvement.
    \item \textbf{Retention and Transfer}: After a minimum 30-minute break, participants completed 5 laps to measure the skill retention, and 5 laps on the reverse track to measure the skill transfer.
    \item \textbf{Questionnaires}: Participants answered questionnaires to measure subjective assessment of the training method.
\end{enumerate}

\subsection{Metrics} \label{Performance Metrics}
The following metrics were used to quantify skill acquisition and evaluate the two different training methods:
\begin{itemize}
    \item \textbf{Gap Closing Rate}: The percentage reduction of the lap time difference relative to the optimal lap time (26.8 s). A positive value indicates a larger improvement.
    \item \textbf{Vehicle Control Adaptation}: Changes in vehicle control were evaluated through speed and force utilization, trajectory, and braking profile.
    \item \textbf{Subjective Workload}: NASA-TLX scores~\cite{Hart2006-vb} for the cognitive and physical demands.
    \item \textbf{System Acceptance}: The Acceptance Scale~\cite{Van_Der_Laan1997-aw} to assesses perceived usefulness and satisfaction. 
\end{itemize}

\subsection{Statistical Analysis} \label{Statistical Analysis}
Given the pilot nature of this study, no inferential statistical tests were conducted because the sample size was insufficient to achieve adequate statistical power for the outcome measures of interest. Results are reported as means and standard deviations for descriptive purposes, and used as the basis for interpretation, following conventions for early-stage feasibility studies.
\section{Results} \label{Results}
\subsection{Overall Driving Performance}
\begin{figure}[htbp]
    \centering
    \includegraphics[width=0.8\linewidth]{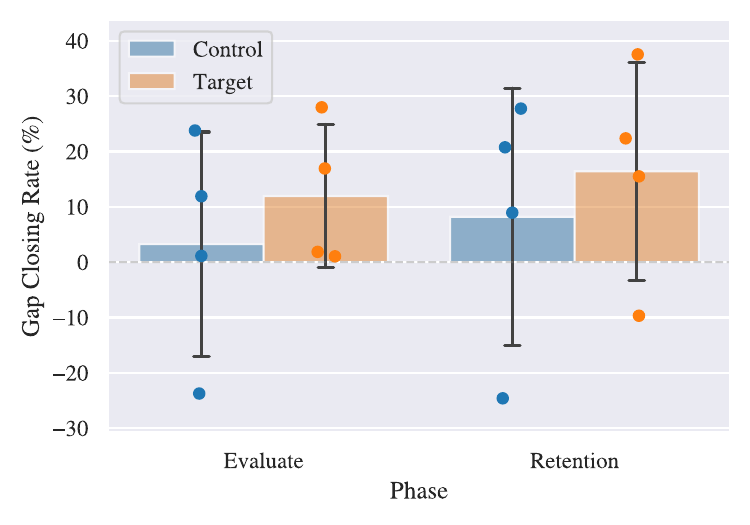}
    \caption{Gap closing rate for the normal track direction.}
    \label{fig:lap_time_improvement_rate_normal_direction}
\end{figure}

Participants in the Target condition showed a trend toward greater improvement toward the optimized lap time compared to the Control condition in both Evaluation and Retention phases, as illustrated in \figurename~\ref{fig:lap_time_improvement_rate_normal_direction}. During the Evaluation phase, the Target condition achieved a higher mean gap closing rate (M = 11.95\%, SD = 12.94) than the Control condition (M = 3.27\%, SD = 20.25). A similar pattern was observed in the Retention phase, where the Target condition maintained higher performance (M = 16.43\%, SD = 19.70) compared to the Control condition (M = 8.21\%, SD = 23.21). Across both phases, the Target condition consistently trended greater improvement toward the optimal lap time. Performance also increased from Evaluation to Retention within both groups, indicating continued improvement after the break period.

\subsection{Skill Transfer to Reverse Track}
Skill transfer was evaluated using a reverse-track driving task, which required participants to apply the learned driving strategy in the opposite direction.

\begin{figure}[htbp]
    \centering
    \includegraphics[width=0.8\linewidth]{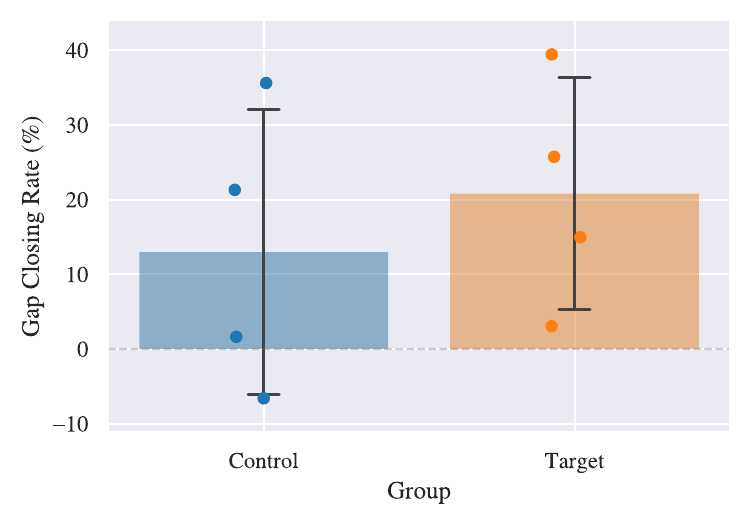}
    \caption{Gap closing rate for the reverse track evaluation.}
    \label{fig:lap_time_improvement_rate_reverse_direction}
\end{figure}

Participants in the Target condition showed larger improvement toward the optimized lap time compared to the Control condition (\figurename~\ref{fig:lap_time_improvement_rate_reverse_direction}). The mean gap closing rate in the reverse track evaluation was higher in the Target condition (M = 20.79\%, SD = 15.50) than in the Control condition (M = 12.98\%, SD = 19.09).
This preliminary result suggests that the performance gains observed in the Target condition were not limited to the practiced track direction and were better transferred to the reversed driving context.

\subsection{Vehicle Control Adaptation}
We further analyze changes in vehicle control. Specifically, we examine speed and force utilization per segment, as well as changes in overall trajectory and braking profiles over time.

\subsubsection{Speed and Force Utilization}

\begin{figure}[htbp]
    \centering
    \includegraphics[width=1.0\linewidth]{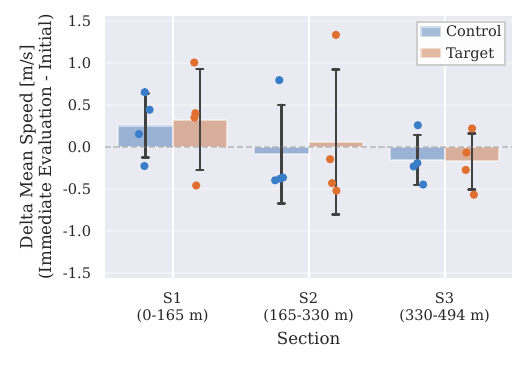}
    \caption{Changes in mean speed across track segments.}
    \label{fig:segment_analysis_mean_velocity}
\end{figure}

\begin{figure}[htbp]
    \centering
    \includegraphics[width=1.0\linewidth]{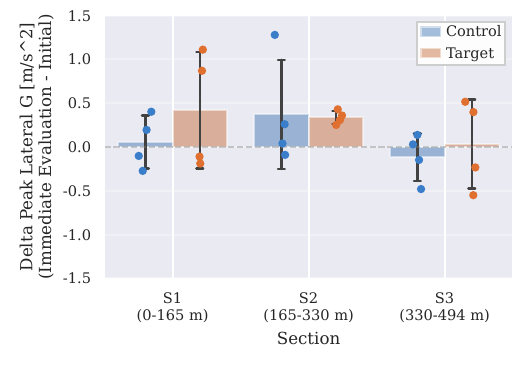}
    \caption{Changes in peak lateral acceleration across track segments.}
    \label{fig:segment_analysis_lat_g}
\end{figure}

\figurename~\ref{fig:segment_analysis_mean_velocity} and \figurename~\ref{fig:segment_analysis_lat_g} show the changes in mean speed and peak lateral acceleration across three track segments (\textbf{S1}--\textbf{S3}). The \textbf{S1} begins with a high-speed entry and features a gradually decreasing corner radius. Consequently, it is one of the most challenging sections of the track, requiring the driver to smoothly transition grip demands from longitudinal braking to lateral cornering force while fully utilizing the limits of the tire friction circle.

The Target group exhibited larger increases in both mean speed (Target: M = 0.32, SD = 0.60; Control: M = 0.26, SD = 0.38) and peak lateral acceleration (defined as the 99th percentile of the absolute acceleration;Target: M = 0.42, SD = 0.67; Control: M = 0.06, SD = 0.30) in \textbf{S1}. These increases indicate a potential recalibration of perceived cornering limits in the segment, effectively reducing their previously conservative safety margins.
We did not observe a meaningful difference between segments \textbf{S2} and \textbf{S3}.

\subsubsection{Trajectory}
\begin{figure}[htbp]
    \centering
    \includegraphics[width=1.1\linewidth]{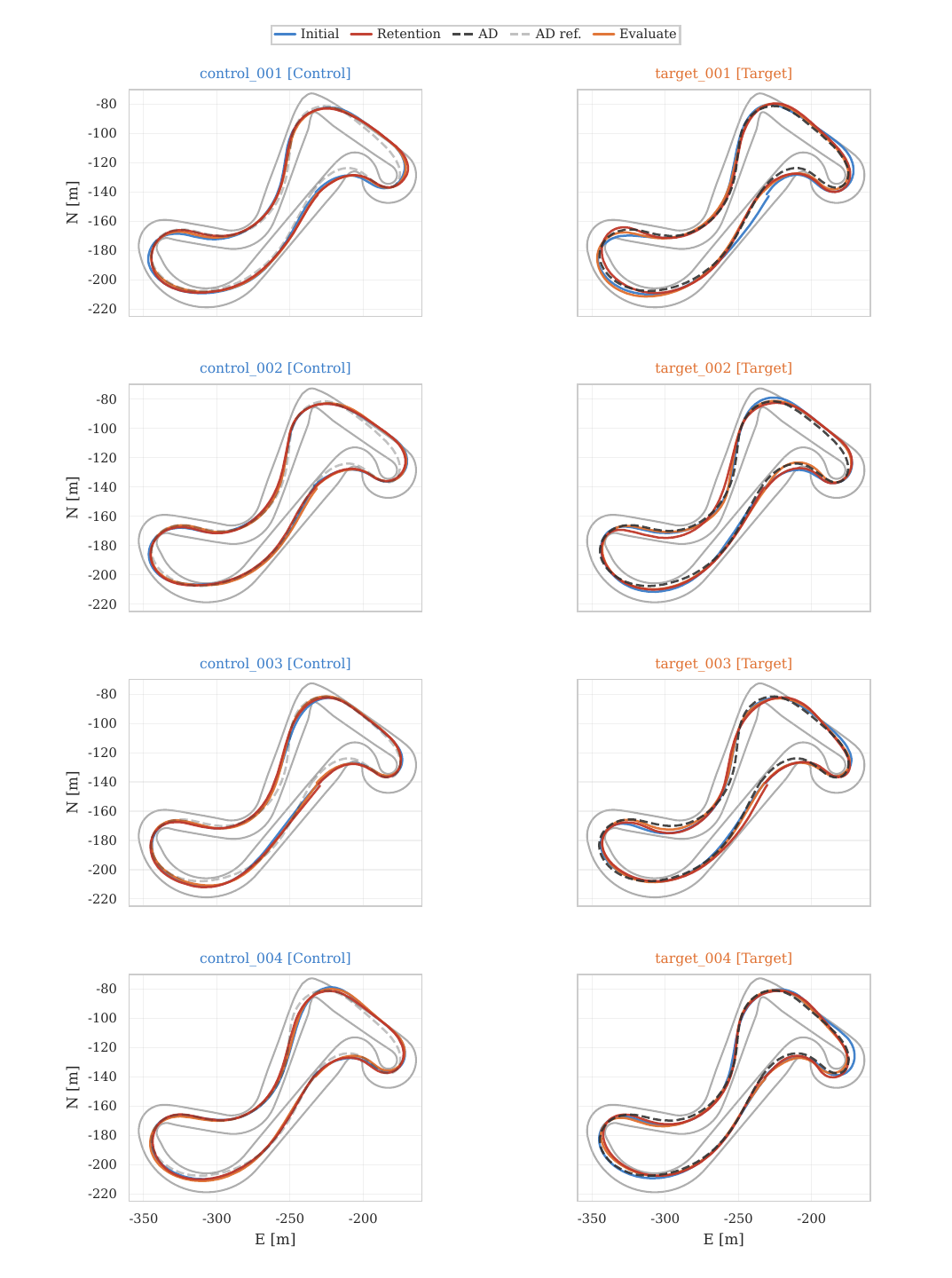}
    \caption{Trajectory comparison. Driving trajectories of Target participants (right) and Control participants (left), showing how they change across phases.}
    \label{fig:trajectory_overview}
\end{figure}

We analyzed the participants' driving trajectories both visually and quantitatively. \figurename~\ref{fig:trajectory_overview} illustrates the trajectories taken by the participants of the Control group (left) and the Target group (right) across the different phases. To further evaluate this adaptation, we computed the G-weighted root-mean-square error (RMSE) of the trajectories , where each point is weighted by the total acceleration magnitude of the AD reference, emphasizing deviations at dynamically critical zones such as cornering and braking.

\begin{figure}[htbp]
    \centering
    \includegraphics[width=0.8\linewidth]{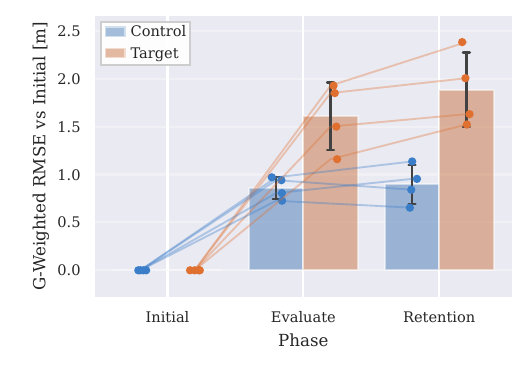}
    \caption{Trajectory G-weighted RMSE analysis: Exploration measured by deviation from the initial trajectory.}
    \label{fig:trajectory_change_wrmse_vs_initial}
\end{figure}

As shown in \figurename~\ref{fig:trajectory_overview} and~\ref{fig:trajectory_change_wrmse_vs_initial}, the Target group demonstrated substantially larger G-weighted deviations from their initial trajectory during both the Evaluation (Target: M = 1.61, SD = 0.35; Control: M = 0.86, SD = 0.11) and Retention phases (Target: M = 1.88, SD = 0.39; Control: M = 0.90, SD = 0.20). This suggests that the AD experience prompted participants to explore new spatial strategies, particularly in dynamically critical regions, rather than adhering to their initial patterns. In contrast, the Control group exhibited relatively small deviations from their baseline, indicating limited behavioral exploration.

\begin{figure}[htbp]
    \centering
    \includegraphics[width=0.8\linewidth]{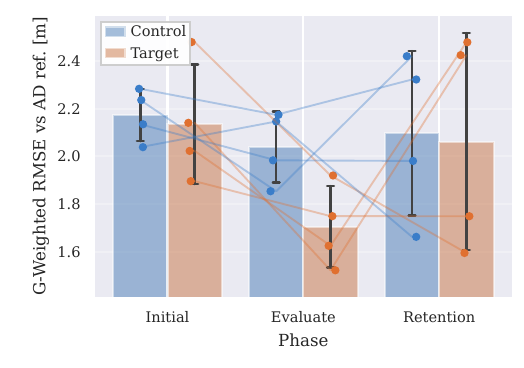}
    \caption{Trajectory G-weighted RMSE analysis: Convergence measured by deviation from the AD expert trajectory.}
    \label{fig:trajectory_change_wrmse_vs_ad}
\end{figure}

While the Target group exhibited greater exploration from their initial trajectory, they appeared to more closely follow the AD expert trajectory during the Evaluation phase (Target: M = 1.71, SD = 0.17; Control: M = 2.04, SD = 0.15) as illustrated in \figurename~\ref{fig:trajectory_change_wrmse_vs_ad}. However, this convergence did not persist in the Retention session (Target: M = 2.06, SD = 0.45; Control: M = 2.10, SD = 0.34), suggesting that the effect may reflect temporary adaptation rather than the internalization of the trajectory.

\subsubsection{Braking Profile}
\begin{figure}[htbp]
    \centering
    \includegraphics[width=0.95\linewidth]{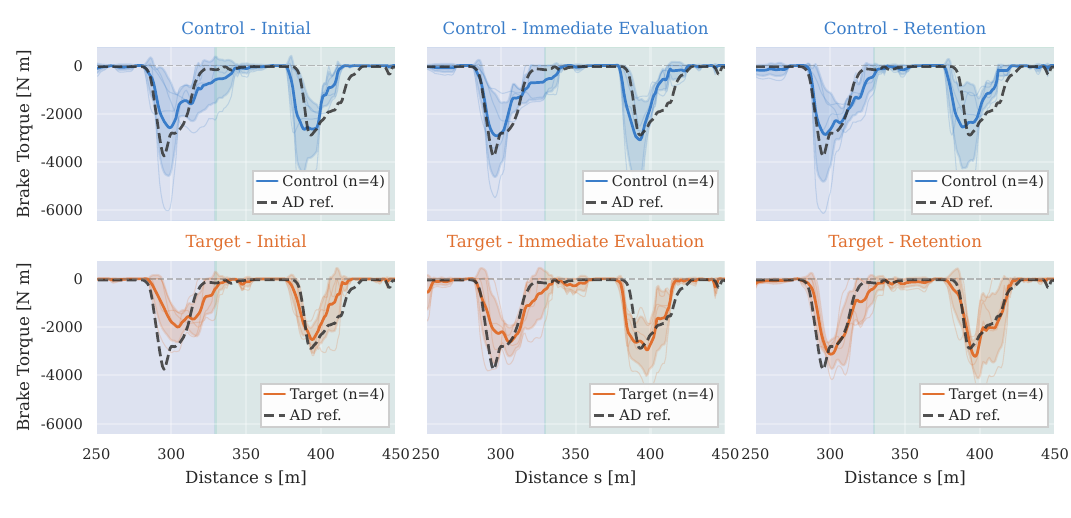}
    \caption{Brake torque profiles along the track distance.}
    \label{fig:brake_profile}
\end{figure}

To understand the change in longitudinal vehicle control, we analyzed braking torque profiles along the track. \figurename~\ref{fig:brake_profile} compares the distribution of braking patterns between the groups against the AD reference. 

During the Initial phase, both groups exhibited conservative braking strategies characterized by prolonged and lower-peak torque applications. Following the intervention, the Target group demonstrated a distinct shift toward the AD expert's limit-handling behavior. Their braking profiles in the Evaluation and Retention phases show high-intensity braking, characterized by sharp peaks that align closely with the AD's at 300 m and 400 m. In contrast, the Control group's braking profiles remained relatively broad and did not match those of the AD.

%
%
%
%

\subsection{Subjective Workload}
Overall workload was higher in the Target condition (M = 12.71, SD = 2.07) than in the Control condition (M = 9.79, SD = 3.03). All sub-scale comparisons are described in Table~\ref{tab:nasa-tlx}.

The largest difference was observed in Physical Demand, which was substantially higher in the Target condition (M = 17.25, SD = 1.71) than in the Control condition (M = 5.00, SD = 8.00). As the Target condition involved experiencing high speed and acceleration, this increase is likely associated with the intense ride rather than task complexity.

Temporal Demand was moderately higher in the Target condition (M = 12.00, SD = 5.16) than in the Control condition (M = 7.50, SD = 5.26). In the Control condition, its self-paced format likely reduced perceived Temporal Demand compared to the real-time progression of the AD ride.

Overall, the pattern suggests that the Target group's embodied exposure increased physical load without largely increasing cognitive workload.

\begin{table}[t]
\renewcommand{\arraystretch}{1.3}
\caption{NASA-TLX scores (mean $\pm$ SD). The Target condition showed a higher workload, primarily driven by increased Physical Demand.}
\label{tab:nasa-tlx}
\centering
\begin{tabular}{lcc}
\hline
\textbf{Dimension} & \textbf{Control} & \textbf{Target} \\
\hline
Mental Demand   & 16.50 $\pm$ 3.11 & 13.75 $\pm$ 4.57 \\
\textbf{Physical Demand} & \textbf{5.00 $\pm$ 8.00}  & \textbf{17.25 $\pm$ 1.71} \\
Temporal Demand & 7.50 $\pm$ 5.26  & 12.00 $\pm$ 5.16 \\
Performance     & 9.00 $\pm$ 3.37  & 9.25 $\pm$ 6.34 \\
Effort          & 15.00 $\pm$ 2.58 & 16.50 $\pm$ 2.65 \\
Frustration     & 5.75 $\pm$ 2.99  & 7.50 $\pm$ 3.00 \\
\hline
Overall Score & 9.79 $\pm$ 3.03  & 12.71 $\pm$ 2.07 \\
\hline
\end{tabular}
\end{table}

\subsection{System Acceptance}
Table~\ref{tab:acceptance} shows the Acceptance Scale for both conditions. Satisfying score was substantially higher in the Target condition (M = 1.44, SD = 0.52) than in the Control condition (M = 0.44, SD = 0.43), suggesting that AD ride elicited stronger positive affective responses than watching a video. This, however, may be due to the novelty of autonomous driving itself. Perceived Usefulness was comparable across conditions (Control: M = 1.25, SD = 0.30; Target: M = 1.35, SD = 0.55), indicating that both formats were considered similarly useful for learning.
\begin{table}[t]
\renewcommand{\arraystretch}{1.3}
\caption{System Acceptance Scores (Mean $\pm$ SD)}
\label{tab:acceptance}
\centering
\begin{tabular}{lcc}
\hline
\textbf{Dimension} & \textbf{Control} & \textbf{Target} \\
\hline
Usefulness  & 1.25 $\pm$ 0.30 & 1.35 $\pm$ 0.55 \\
\textbf{Satisfying}  & \textbf{0.44 $\pm$ 0.43} & \textbf{1.44 $\pm$ 0.52} \\
\hline
\end{tabular}
\end{table}

\subsection{Open-Ended Responses}
We identified four themes in participants' open-ended responses about the learning method they experienced.

\subsubsection{Bodily Load as Informative Feedback}
Although the NASA-TLX results indicated higher perceived physical demand in the Target condition, they interpreted it as informative rather than burdensome. Three of the four participants explicitly mentioned the value of experiencing G-forces and vehicle dynamics. For instance, \textbf{P001} described the ride as \textit{``providing a reference for the level of G to generate.''} \textbf{P003} noted that experiencing \textit{``the car’s limit behavior and speed sensation at each corner was useful.''}

\subsubsection{Ideal Racing Line Learned Across Conditions}
Both learning methods helped them understand the ideal racing line. Two of four participants in the Target group and three of four in the Control group stated that the task helped them recognize appropriate trajectory choices. \textbf{P005} mentioned that \textit{``especially the line through the first corner was helpful.''} \textbf{P008} reported that \textit{``noticing differences from my own driving line led to new discoveries.''}

\subsubsection{Missing Steering/Pedals Info in Control Condition}
All participants in the Control condition reported that the missing cues for steering, throttle, and braking constrained their learning. \textbf{P008} wrote, \textit{``Since it was a video, I could not grasp the sense of speed or accelerator and brake operations.''} \textbf{P009} explained that \textit{``although throttle input could be inferred from engine sound, it was unclear at which point braking or throttle-off was performed.''}

\subsubsection{Advantages Over Human Instructors}
The AD demonstration was perceived as advantageous for its repeatability and alignment of viewpoint. Two participants in the Target group mentioned these benefits. \textbf{P005} wrote \textit{``Impressed that the car maintained a stable line despite tire degradation,''} and \textbf{P001} remarked \textit{``the autonomous laps were stable and repeatable, making them easier to reference.''} The same participant added that \textit{``experiencing the laps from the driver’s seat made it easier to learn compared to riding as a passenger.''} 
\section{Discussion} \label{Discussion}
\subsection{Recalibration of Control Limits Rather Than Memorization}
The results in the Target condition indicate that participants did not simply memorize a demonstrated trajectory, but instead updated their internal understanding of feasible vehicle control limits. Despite deviating from the AD reference trajectory in the Retention phase, participants increased their speed and lateral acceleration use and improved their lap times. Furthermore, performance gains were also observed in the reverse track condition. Some participants explicitly mentioned “learning the limits” in their open-ended responses as well.

Drivers typically operate within a self-imposed safety margin that is well below the vehicle's physical limits. The AD ride-along may have effectively recalibrated this margin by exposing participants to stable, repeatable executions at higher limits, allowing them to reassess what is controllable.

\subsection{Why AD Observation May Outperform Video Observation}
The interpretation above helps explain why the AD ride-along was more effective than video observation. The limits of vehicle control, particularly lateral and longitudinal G, are perceived through vestibular and somatosensory inputs. Experiencing the AD demonstration allows participants to form control policies grounded in these bodily sensations of acceleration and force.

In contrast, video-based observation primarily provides visual information, which constrains learning to cues such as speed and spatial positioning. As a result, such learning may remain tied to specific trajectories and be less transferable to novel contexts, like in the reverse condition. In addition, the driver-seat perspective in the AD provides more accurate, physically consistent visual information, such as optical flow and depth cues tightly coupled with motion. Video observation lacks this coupling, further limiting the learner’s ability to infer actionable control strategies.

\section{Limitations}
This study is subject to several limitations. First, the sample size was small (N = 8), which precludes statistical inference and limits the generalizability of the findings. The reported results should therefore be interpreted as preliminary, and no claims of statistical significance are made. That said, consistent trends were observed across multiple measures, including performance, vehicle control, and subjective responses, collectively providing convergent preliminary evidence on the potential benefit of the AD demonstrations.

Second, the participant pool lacked diversity, particularly in terms of driving skill. All participants had intermediate baseline driving ability, despite not regularly engaging in high-limit driving. This may have amplified the observed effects, as such participants are likely capable of interpreting embodied feedback and translating it into actionable driving strategies. In contrast, novice drivers may not be able to fully utilize or extract meaningful information from AD demonstrations without additional instruction or scaffolding. 

Third, the study does not address long-term learning effects. Although both immediate and short-term retention (after a 30-minute break) were evaluated, it remains unclear whether the observed improvements persist over longer timescales, such as days or months. 
\section{Conclusion}
%
%

This study investigated whether autonomous driving (AD) systems can support embodied observational learning of high-performance driving at the limits of vehicle dynamics. Compared to video-based observation, AD ride-along was associated with trends toward greater performance improvement, better short-term retention, and stronger transfer to a reversed track. 
The preliminary results are consistent with recalibration of perceived control limits, supporting the development of generalizable skills rather than memorization of specific trajectories and control.

While these findings are exploratory and require confirmation, given the small sample size, they provide preliminary evidence for AD systems as consistent and repeatable pedagogical agents. Future work with larger, more diverse samples and inferential statistical analysis is needed to confirm these trends and establish the boundary conditions under which embodied AD demonstrations facilitate motor learning.

\bibliographystyle{IEEEtran}
\bibliography{ieee_smc_2026}

\end{document}